\documentclass[twocolumn]{aastex701}
\usepackage{amssymb}
\usepackage{amsmath}
\usepackage{xcolor}
\usepackage[table]{xcolor}
\usepackage{booktabs} 
\usepackage{multirow}
\makeatletter
\let\tablenum\@undefined
\makeatother

\usepackage{siunitx}
\begin{document}
\title{Discrepancy between boron-to-carbon ratio and the spectra of primary cosmic rays}
\author[0009-0001-3528-5910]{Ankit Hariram Yadav$^\dagger$}
\email[show]{$^\dagger$ankit.yadav@ku.ac.ae}
\affiliation{Department of Physics, Khalifa University of Science and Technology, PO Box 127788, Abu Dhabi, United Arab Emirates}
\author[0000-0002-7066-3614]{Satyendra Thoudam$^\ddagger$}
\email[show]{$^\ddagger$satyendra.thoudam@ku.ac.ae}
\affiliation{Department of Physics, Khalifa University of Science and Technology, PO Box 127788, Abu Dhabi, United Arab Emirates}
\date{\today}

\begin{abstract}
New space-based measurements of cosmic rays up to energies of $\sim\, 10^5$~GeV/nucleon by the AMS-02, CALET and DAMPE experiments have revealed puzzling features in the energy spectra and secondary-to-primary flux ratios of cosmic rays. Within a standard diffusion model of cosmic-ray propagation in the Galaxy, we show that propagation parameters determined from the observed boron-to-carbon ratio fail to reproduce the measured spectra above $\sim\,10^3$~GeV/nucleon, in contrast to general predictions. This result follows from a comprehensive analysis of multiple cosmic-ray species from protons to iron combined with the boron-to-carbon ratio within a Bayesian framework using Markov Chain Monte Carlo technique. We demonstrate that introducing a rigidity dependent hardening in the source spectrum does not resolve the discrepancy consistently across all species. We find that the inclusion of a nearby cosmic-ray component, in addition to the source hardening, {offers a plausible solution to this} issue while simultaneously explaining all the observed spectral features up to $\sim\,2\times 10^5$~GeV/nucleon.
\end{abstract}


\section{Introduction} 
\label{sec:Introduction}
Recent high-precision measurements of cosmic rays (CRs) by new-generation experiments such as the Alpha Magnetic Spectrometer (AMS-02;~\citealp{ams_proton_2015,ams_carbon_oxygen_2017,ams_boron_2018,ams_neon_magnesium_silicon_2020,ams_iron_2021}), Calorimetric Electron Telescope (CALET;~\citealp{calet_carbon_oxygen_2020,calet2022_proton_2022,calet_boron_2022,calet_helium_2023}), and the Dark Matter Particle Explorer (DAMPE;~\citealp{dampe_bc_2022,dampe_proton_helium_carbon_oxygen_iron_2026}) have revealed puzzling features in the spectra of CR nuclei and the secondary-to-primary flux ratios (s/p).
These features include a spectral hardening above $\sim\,300$~GeV/nucleon (GeV/n), a subsequent steepening producing a bump-like structure at $\sim\,10^4$~GeV/n, and indications of an additional hardening around $10^5$~GeV/n, as well as a pronounced break in the boron-to-carbon ratio (B/C) at $\sim\,100$~GeV/n. These observations deviate significantly from the smooth power-law behavior predicted by the standard theories of CR origin and transport in the Galaxy, which combines diffusive shock acceleration (DSA;~\citealp{Krymskii1977,Bell1978, Blandford1978}) with Galactic propagation based on spatial diffusion and escape~\citep{Ptuskin1976}.

Possible explanations for the spectral hardening above $\sim\,300$~GeV/n include contributions from nearby discrete CR sources {~\citep{Thoudam2012, Bernard2013}}  as well as global effects related to CR acceleration such as an intrinsic hardening in the source injection spectrum {~\citep{Ohira2011, Ptuskin2013}} and propagation, including a break in the rigidity-dependent diffusion coefficient {~\citep{Blasi2012,Tomassetti2012}}  and the re-acceleration of CRs by weak shocks encountered during their transport through the Galaxy {~\citep{Thoudam_2014}}. It remains unclear whether this spectral hardening is related to the observed bump at $\sim\,10^4$~GeV/n. Current interpretations of this bump broadly fall into two categories: models based on multiple populations of the global CR flux {~\citep{2026arXiv260208223A}}, and scenarios that combine a smooth background component with local effects such as contribution from nearby sources {~\citep{Bhadra2025,Yuan_2026}}  or local reacceleration of background CRs {~\citep{Malkov2021}}. However, many of these studies either do not incorporate a fully consistent treatment of all the latest observational data or fail to simultaneously reproduce all the observed spectral features satisfactorily.

In this paper, we present results from a comprehensive and self-consistent analysis of the observed features in CR spectra below $\sim\,10^5$~GeV/n and B/C ratio within the framework of a pure diffusion model of CR propagation. Using a Bayesian approach based on Markov Chain Monte Carlo technique, we show that the diffusion coefficient inferred from the recent B/C measurements fails to simultaneously reproduce the observed spectra above $\sim\,10^3$~GeV/n, contrary to common predictions. A similar finding has been recently reported, where it was suggested that a hardening in the CR source spectrum can explain the discrepancy~\citep{Chen_2025_ICRC_break_in_D_not_sufficient}. In this study, we demonstrate that such a scenario cannot provide a satisfactory solution when a rigidity dependent source hardening is implemented consistently across all species. We further show that inclusion of a nearby CR component, in addition to the source hardening, provides a natural and consistent solution, allowing a simultaneous description of all observed spectral features below $\sim\,10^5$~GeV/n. These findings pose severe challenges to existing models of spectral hardening above $\sim\,300$~GeV/n, indicating that no single model can independently account for the full set of observations.

\section{Propagation of Galactic cosmic rays}
\label{sec:Propagation_GCRs}
At energies above a few GeV, which is the main focus of this work, CR transport is largely dominated by spatial diffusion, driven by scattering off magnetic field irregularities or self-excited Alfv$\acute{\mathrm{e}}$n waves in the Galaxy  \citep{Skilling1975, Berezinskii1990}. For a stationary and uniform distribution of sources in the Galactic disk, the propagation can be described by the diffusion equation {~\citep{Thoudam2013b}},
\begin{equation}
\label{eq-diffu}
\nabla\cdot(D\nabla N)-\eta v\sigma\delta(z)N=-Q,
\end{equation}
where $N(r,z,E)$ denotes the number density of particles with kinetic energy/nucleon $E$ at position $(r, z)$ in cylindrical coordinates. The first term describes diffusion, while the second term accounts for losses due to inelastic collisions with the interstellar matter (ISM). Here, $D(E){\equiv D[R(E)]}$ is the diffusion coefficient {given by Equation~(\ref{eq-D})}, $\eta$ is the averaged surface density of the ISM in the Galactic disk, $v$ is the particle velocity and $\sigma(E)$ is the interaction cross-section. For primary CRs, the source term is given by $Q(r,z,E)=\nu Q(E)\delta(z)$, where $\nu=25$~Myr$^{-1}$~kpc$^{-2}$ represents the surface rate of source occurrence in the Galactic disk, corresponding to $\sim\, 3$ supernova (SN) explosions per century in the Galaxy~\citep{Grenier2000}, and $Q(E)=kE^{-\Gamma}$ is the source spectrum with $k$ proportional to the fraction $f$ of SN explosion energy ($10^{51}$~ergs) transferred to CRs and $\Gamma$ is the source index. For secondary CRs, produced through interactions of primaries with the ISM, the source term in Equation~(\ref{eq-diffu}) becomes $Q(r,z,E)=\eta v \sigma_\mathrm{ps}N(r,z,E)\delta(z)$, where $N$ is the primary CR density and $\sigma_\mathrm{ps}$ is the cross-section for secondary production. The diffusion region is modeled as a cylinder with vertical boundaries at $z=\pm 5$~kpc and no radial boundaries~\citep{Thoudam2013b}. The diffusion coefficient is parameterized as a double broken power law in particle rigidity $R$ (in GV) with breaks at $R_1$ and $R_2$ ($R_2\gg R_1$) as,
\begin{equation}
\label{eq-D}
D(R)=D_0\,\beta\,R^{\delta_0}
\prod_{i=1}^{2}
\left[
\frac{1+(R/R_i)^{1/s_i}}
     {1+(1/R_i)^{1/s_i}}
\right]^{\Delta_i s_i},
\end{equation}
where {$R=(A/Z)\sqrt{E(E+2m_p)}$, with $A$ and $Z$ denoting the mass number and charge number of the CR nuclei, respectively, and $m_p$ the proton mass}, $D_0$ is the diffusion constant, $\beta=v/c$ with $c$ the velocity of light, $\Delta_1=\delta_1-\delta_0$, $\Delta_2=\delta_2-\delta_1$, and  $s_1$ and $s_2$ control the smoothness of the function around $R_1$ and $R_2$ respectively. {Equation (\ref{eq-D}) reduces to the standard form of $D(R)$ with indices $\delta_0$, $\delta_1$, and $\delta_2$ in asymptotic regimes as,}
\[
D(R)\propto\beta
\begin{cases}
R^{\delta_0}, & R< R_1,\\
R^{\delta_1}, & R_1< R< R_2,\\
R^{\delta_2}, & R> R_2,
\end{cases}
\]
 The functional form of Equation~(\ref{eq-D}) is motivated by the observed shape of B/C ratio. We fix $s_1=0.05$ and $s_2=0.35$, with the latter, particularly important for this study, systematically optimized to minimize its impact on $\delta_1$ and $\delta_2$ while still reproducing the observed behavior of B/C around $\sim\,100$~GeV/n. This choice restricts the influence of $s_2$ to within approximately $\pm\ln 2$ around $\ln R_2$.

We assume that both the CR source distribution and the ISM extend radially up to 20~kpc in the Galactic disk. We adopt an average ISM surface density of $\eta=5.17\times 10^{20}$ hydrogen atoms cm$^{-2}$~\citep{Thoudam2013b}, obtained based on the measurements of atomic hydrogen distribution \citep{Gordon1976,Cox1986} and molecular hydrogen \citep{Bronfman1988} in the Galaxy. This average density corresponds to an effective 5~kpc disk region around the Earth, equivalent to the vertical diffusion boundary considered in this work. We also include a $10\%$ helium fraction. The inelastic collision cross-sections are taken from \cite{Kelner2006} for protons and from \cite{Letaw1983} for heavier nuclei, while secondary boron ($^{11}$B and $^{10}$B) production from carbon and oxygen primaries is calculated using the cross-sections from \cite{Heinbach1995}.
 
\section{Analysis method and application to cosmic-ray data}
\label{sec:Analysis}

\begin{figure}[t]
\centering
\includegraphics[width=\columnwidth]{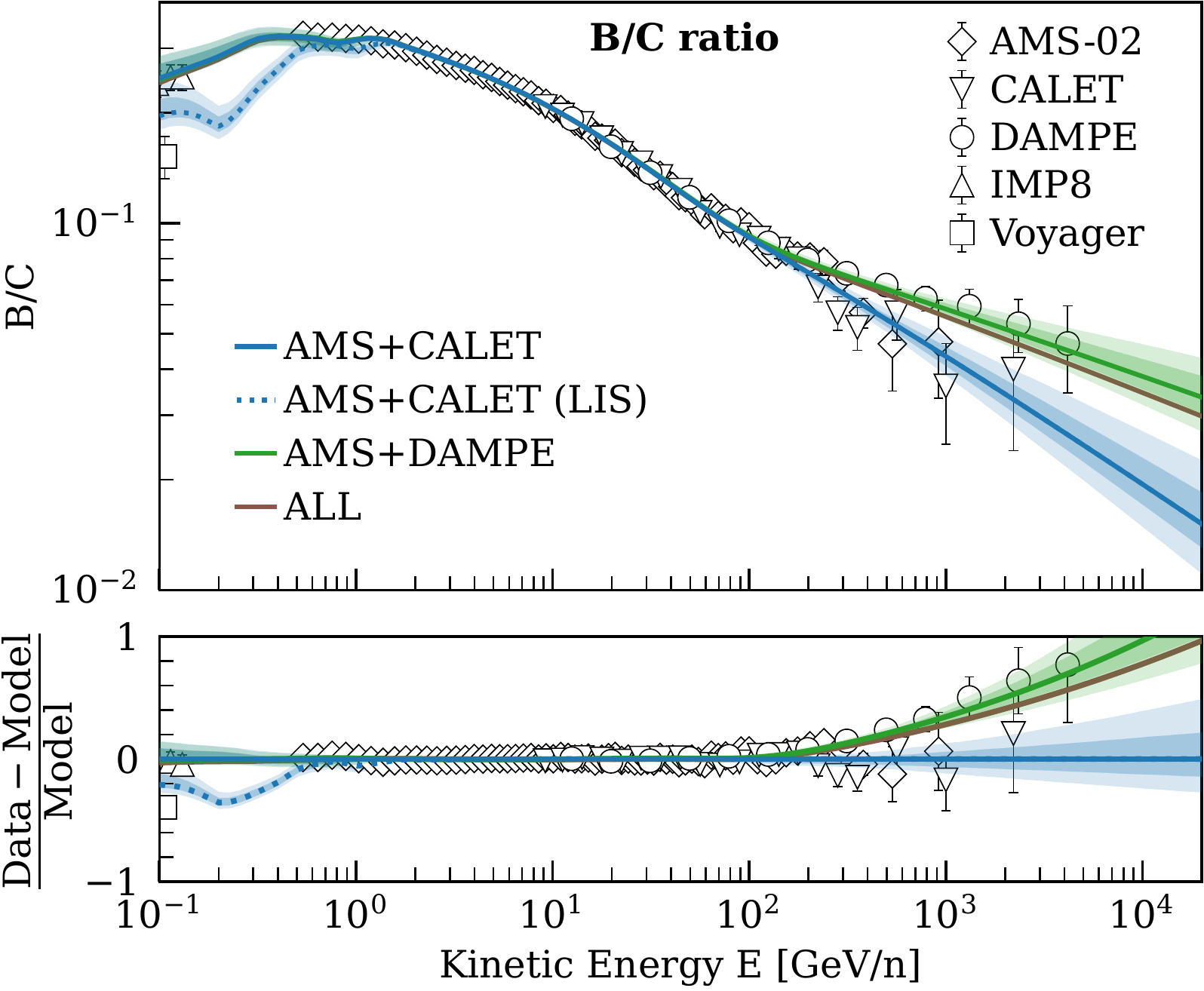}

\caption{\label{fig:BC-fit} Top: B/C fits to data from Voyager~\citep{voyager_proton_helium_carbon_oxygen_boron_2016}, IMP8~\citep{GarciaMunoz1987}, AMS-02~\citep{ams_boron_2018}, CALET~\citep{calet_boron_2022}, and DAMPE~{\citep{dampe_bc_2022}}. Solid lines show the best-fit results for the three high-energy dataset combinations: AMS+CALET (blue), AMS+DAMPE (green), and AMS+CALET+DAMPE (ALL, brown). Low-energy data points remain the same in all cases. The blue dotted line denotes the local interstellar spectrum (LIS) for the AMS+CALET fit. {The darker and lighter shaded bands represent the 68\% and 95\% credible bands, respectively, derived from 1000 posterior samples (Figure~\ref{fig:bc_posteriors_1d_all}, Appendix~\ref{app:posterior_distribution_and_table}). For visual clarity, the credible intervals for the ALL case are not shown.} Bottom: Fit residuals relative to the AMS+CALET best-fit model.}

\end{figure}

The CR intensities $(v/4\pi)N$ and the s/p ratio at the Earth are computed using the analytical solutions of Equation~(\ref{eq-diffu}) for both primary and secondary species, as obtained in \cite{Thoudam2013b}. Model parameters are constrained using a Bayesian analysis framework based on a Markov Chain Monte Carlo (MCMC) method, with the likelihood defined as ${\cal L}=\exp(-\chi^2/2)$ and $\chi^2 =
\sum_{j,i}
\left[y_{\mathrm{j}}(E_\mathrm{i})-y(E_\mathrm{i})\right]^2/
\sigma_\mathrm{j}^{2}(E_\mathrm{i})$, where $y_{\mathrm{j}}(E_\mathrm{i})$ and $\sigma_{\mathrm{j}}(E_\mathrm{i})$ denote the measured value and the uncertainty of a given observable from the $j$-th experiment in the $i$-th energy bin, while $y(E_\mathrm{i})$ denotes the corresponding model prediction. Data from different experiments are assumed to be uncorrelated. The observables include the B/C ratio and the spectra of primary CRs. Uniform priors are adopted for all parameters, which include seven parameters for B/C fit and three parameters for each primary spectrum fit, as detailed below. Posterior samples are generated with the affine-invariant \texttt{emcee} sampler~~\citep{Foreman_Mackey_2013}, using 30 walkers and a hybrid proposal strategy combining \texttt{StretchMove}, \texttt{WalkMove}, and \texttt{DESnookerMove} with weights of 65\%, 25\%, and 10\%, respectively, to ensure efficient search of both global and local regions of the parameter space~~\citep{Foreman_Mackey_2019}.
We assess MCMC convergence using the Gelman--Rubin diagnostic $\hat{R}$~\citep{Vehtari2021}.
Our analysis yields $1.001 < \hat{R} < 1.008$ for all parameters, indicating robust convergence.

For the primary CR and boron spectra, we use data from AMS-02~\citep{ams_proton_2015,ams_carbon_oxygen_2017,ams_boron_2018,ams_neon_magnesium_silicon_2020,ams_iron_2021}, CALET~\citep{calet_carbon_oxygen_2020,calet2022_proton_2022,calet_boron_2022,calet_helium_2023}, and DAMPE~\citep{dampe_boron_2025,dampe_neon_magnesium_silicon_2025,dampe_proton_helium_carbon_oxygen_iron_2026} experiments. For protons and He, we also include measurements from GRAPES-3~\citep{grapes32024_proton_2024} and LHAASO ~\citep{LHAASO_He_2026} experiments respectively. For B/C, we additionally include data from Voyager~\citep{voyager_proton_helium_carbon_oxygen_boron_2016} and IMP8~\citep{GarciaMunoz1987}.
We begin by the B/C fit to determine the diffusion parameters and the solar modulation potential $(D_0,\delta_0,\delta_1,\delta_2,R_1,R_2,\phi_\mathrm{BC})$, keeping the smoothing parameters fixed at $s_1=0.05$ and $s_2=0.35$, and adopting initial C and O source parameters from \cite{Thoudam2013b}. These propagation parameters are then fixed to fit the C and O spectra individually for their source and solar modulation parameters $(f,\Gamma,\phi_\mathrm{P})$. The updated C and O source parameters are subsequently used to recompute the B/C ratio. This procedure is iterated until the propagation parameters converge. With the final set of propagation parameters, the individual primary spectra (H, He, C, O, Ne, Mg, Fe) are fitted to determine their respective $(\Gamma,f,\phi_\mathrm{P})$ values.
\begin{table}[t]
\caption{Model parameters for B/C fits, prior ranges, and best-fit values for the three high-energy dataset combinations: AMS+CALET, AMS+DAMPE, and ALL. Median and 68\% credible intervals are shown in Figure~\ref{fig:bc_posteriors_1d_all}. In all cases, $s_1=0.05$ and $s_2=0.35$.}
\label{tab:BC_params}
\centering
\footnotesize
\setlength{\tabcolsep}{2.5pt}

\renewcommand{\arraystretch}{1.02}
\begin{tabular}{lccccccc}
\hline\hline
Parameter & $D_0$ & $\delta_0$ & $\delta_1$ & $\delta_2$ & $R_1$ & $R_2$ & $\phi_{\rm BC}$ \\
Unit & [$\mathrm{cm^2\,s^{-1}}$] & -- & -- & -- & [GV] & [GV] & [MV] \\
\hline
Prior min
 & $0.5{\times}10^{28}$ & $-1$ & $0$ & $0$ & $0.09$ & $50$ & $400$ \\
Prior max
 & $10{\times}10^{28}$ & $0.5$ & $1$ & $1$ & $10$ & $10^3$ & $800$ \\
\hline
AMS+CALET
 & $6.0{\times}10^{28}$ & $-0.97$ & $0.59$ & $0.37$ & $4.1$ & $136.5$ & $403$ \\
AMS+DAMPE
 & $6.5{\times}10^{28}$ & $-0.98$ & $0.56$ & $0.20$ & $4.0$ & $205.4$ & $400$ \\
ALL
 & $6.5{\times}10^{28}$ & $-0.96$ & $0.56$ & $0.23$ & $4.1$ & $194.8$ & $409$ \\
\hline
\end{tabular}
\renewcommand{\arraystretch}{1}
\end{table}

\begin{table*}[ht]
\caption{Best-fit model parameters for CR spectral fits over the energy range $3-10^5$~GeV/n, obtained using propagation parameters from the three combinations of high-energy datasets (Table~\ref{tab:BC_params}): AMS+CALET, AMS+DAMPE and AMS+CALET+DAMPE (ALL). Prior ranges are $\Gamma \in [1.9,3.0]$, $f \in [0,20]\times 10^{49}\,\mathrm{erg}$, and $\phi_{\mathrm{P}} \in [400,800]\,\mathrm{MV}$. Median values and corresponding 68\% credible intervals for each case are shown in Figure~\ref{fig:primary_1D_posteriors} (Appendix~\ref{app:posterior_distribution_and_table}).
}
\label{tab:source_params_species}
\centering
\renewcommand{\arraystretch}{1.02}
\begin{tabular*}{\textwidth}{@{\extracolsep{\fill}}clcccccccc@{}}
\hline
\hline
Parameter & B/C fit case & H & He & C & O & Ne & Mg & Fe & B \\
\hline
$\Gamma$
& {\footnotesize AMS+CALET} & \num{2.351573} & \num{2.282786} & \num{2.321515} & \num{2.324379} & \num{2.377574} & \num{2.404666} & \num{2.328673} & --- \\
& {\footnotesize AMS+DAMPE} & \num{2.419457} & \num{2.373420} & \num{2.382471} & \num{2.408141} & \num{2.425257} & \num{2.475742} & \num{2.390814} & --- \\
& {\footnotesize ALL}        & \num{2.410612} & \num{2.358908} & \num{2.368871} & \num{2.396644} & \num{2.416008} & \num{2.465699} & \num{2.382865} & --- \\
\hline
\rule{0pt}{2.6ex}%
$f$
& {\footnotesize AMS+CALET} & \num{5.068677} & \num{4.77876e-1} & \num{1.8893e-2} & \num{2.1439e-2} & \num{3.777e-3} & \num{4.813e-3} & \num{4.271e-3} & --- \\
$[\times 10^{49} \; \mathrm{erg}]$ & {\footnotesize AMS+DAMPE} & \num{5.375051} & \num{4.92644e-1} & \num{1.8956e-2} & \num{2.2586e-2} & \num{3.868e-3} & \num{5.205e-3} & \num{4.343e-3} & --- \\
& {\footnotesize ALL}        & \num{5.400622} & \num{4.92405e-1} & \num{1.8900e-2} & \num{2.2578e-2} & \num{3.860e-3} & \num{5.174e-3} & \num{4.362e-3} & --- \\
\hline
$\phi_{\mathrm{P}}$
& {\footnotesize AMS+CALET} & 721 & 400 & 400 & 400 & 400 & 414 & 609 & 400 \\
$[\mathrm{MV}]$ & {\footnotesize AMS+DAMPE} & 800 & 775 & 509 & 800 & 535 & 794 & 800 & 546 \\
& {\footnotesize ALL}        & 800 & 709 & 443 & 763 & 493 & 745 & 800 & 468 \\
\hline
\end{tabular*}
\renewcommand{\arraystretch}{1}
\end{table*}

The B/C fit is performed for three combinations of high-energy datasets:  AMS+CALET, AMS+DAMPE and AMS+CALET+DAMPE (ALL), keeping the low-energy data from Voyager and IMP8 fixed. For each case, primary spectra are fitted using the corresponding propagation parameters. Robustness of the primary fit results is assessed by repeating the fits over different energy ranges, $(3-10^{4}, 3-10^{5}, 10-10^{4}, 10-10^{5})$~GeV/n. In addition, we examine the consistency of the best-fit C and O parameters by comparing the predicted boron spectrum with observations.

\section{Results and discussion}
\label{sec:Results}
Results from the B/C fits above $0.1$~GeV/n are shown in Figure~\ref{fig:BC-fit} (top panel). The solid lines denote the best-fit results for the three combinations of high-energy datasets {AMS+CALET (blue), AMS+DAMPE (green) and ALL (brown) while the darker and lighter shaded bands represent the corresponding 68\% and 95\% credible intervals respectively, determined from 1000 model realizations drawn from the posterior distributions of the propagation parameters shown in Figure~\ref{fig:bc_posteriors_1d_all} (Appendix~\ref{app:posterior_distribution_and_table}). The uncertainty bands are shown only for the AMS+CALET and AMS+DAMPE cases, while those for the ALL case are omitted for visual clarity.} The best-fit parameters are listed in Table~\ref{tab:BC_params}, together with their prior ranges. As expected from the behavior of the data at high energies, the AMS+DAMPE fit (green) produces a sharper break, with parameters $(\delta_1, \delta_2)=(0.56, 0.20)$ and $R_2\sim\,205$~GV ($\sim\,102$~GeV/n), compared to $(0.59, 0.37)$ and $\sim\,136$~GV ($\sim\,68$~GeV/n) for the AMS+CALET fit (blue), while the first break rigidity is similar in both cases with $R_1\sim\,4$~GV. The combined ALL fit (brown) remains close to the AMS+DAMPE result, due to the smaller uncertainties of DAMPE data above $\sim\,100$~GeV/n. The bottom panel of Figure~\ref{fig:BC-fit} shows the residual plots with respect to the {AMS+CALET best-fit model}. Below $R_1$, the fit quality becomes poor as reflected by $\delta_0$ and $\phi_{\rm BC}$ values approaching the lower bounds of their prior ranges. This indicates the known limitation of pure diffusion models at low energies, where additional processes such as convection and re-acceleration become important \citep{Seo1994, Strong1998}. In this work, we restrict our analysis to CR spectra above 3~GeV/n, therefore, this limitation does not impact our results and conclusions.

\begin{figure*}[t]
\centering
\includegraphics[width=0.49\textwidth]{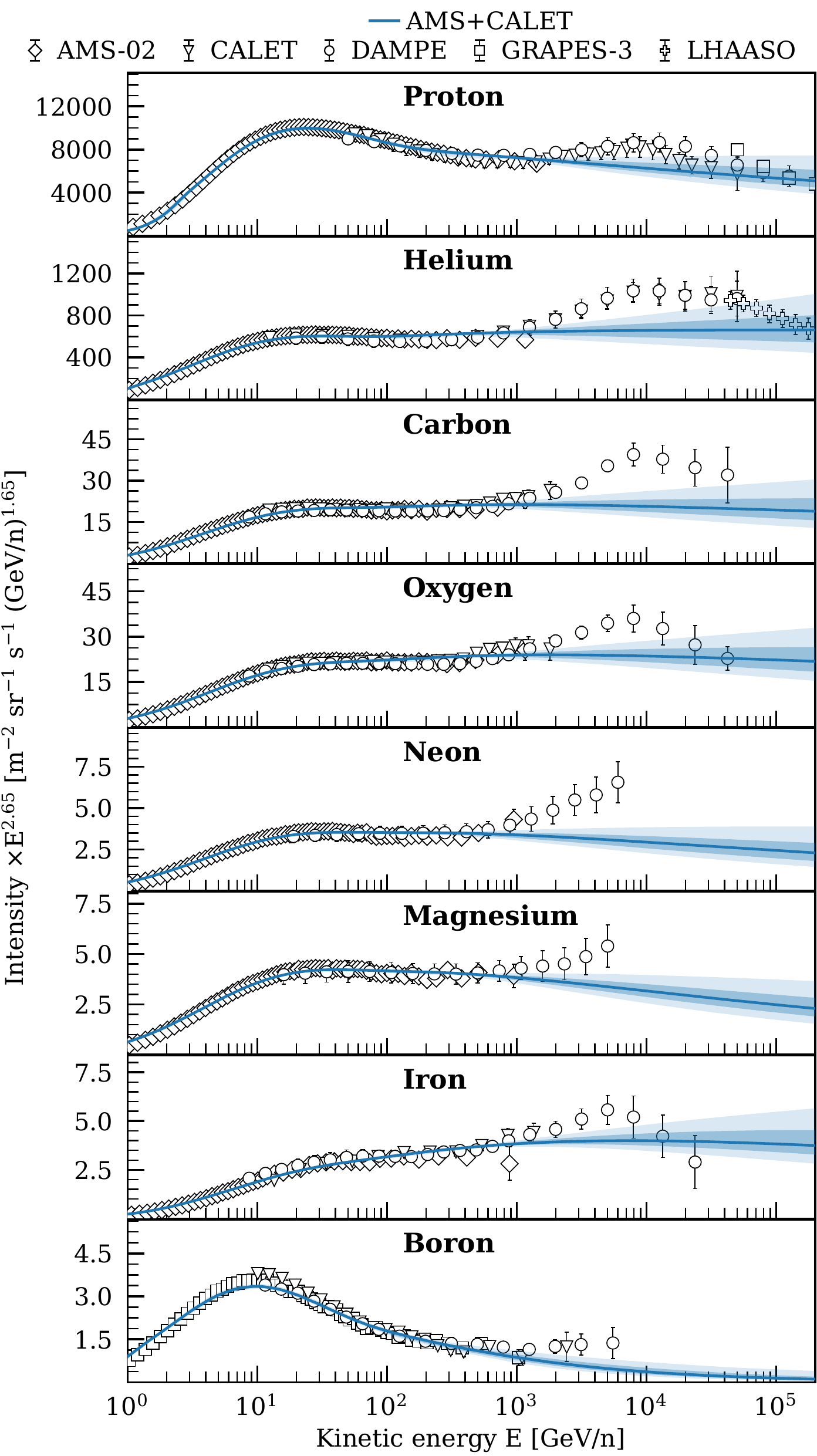}
\hfill
\includegraphics[width=0.49\textwidth]{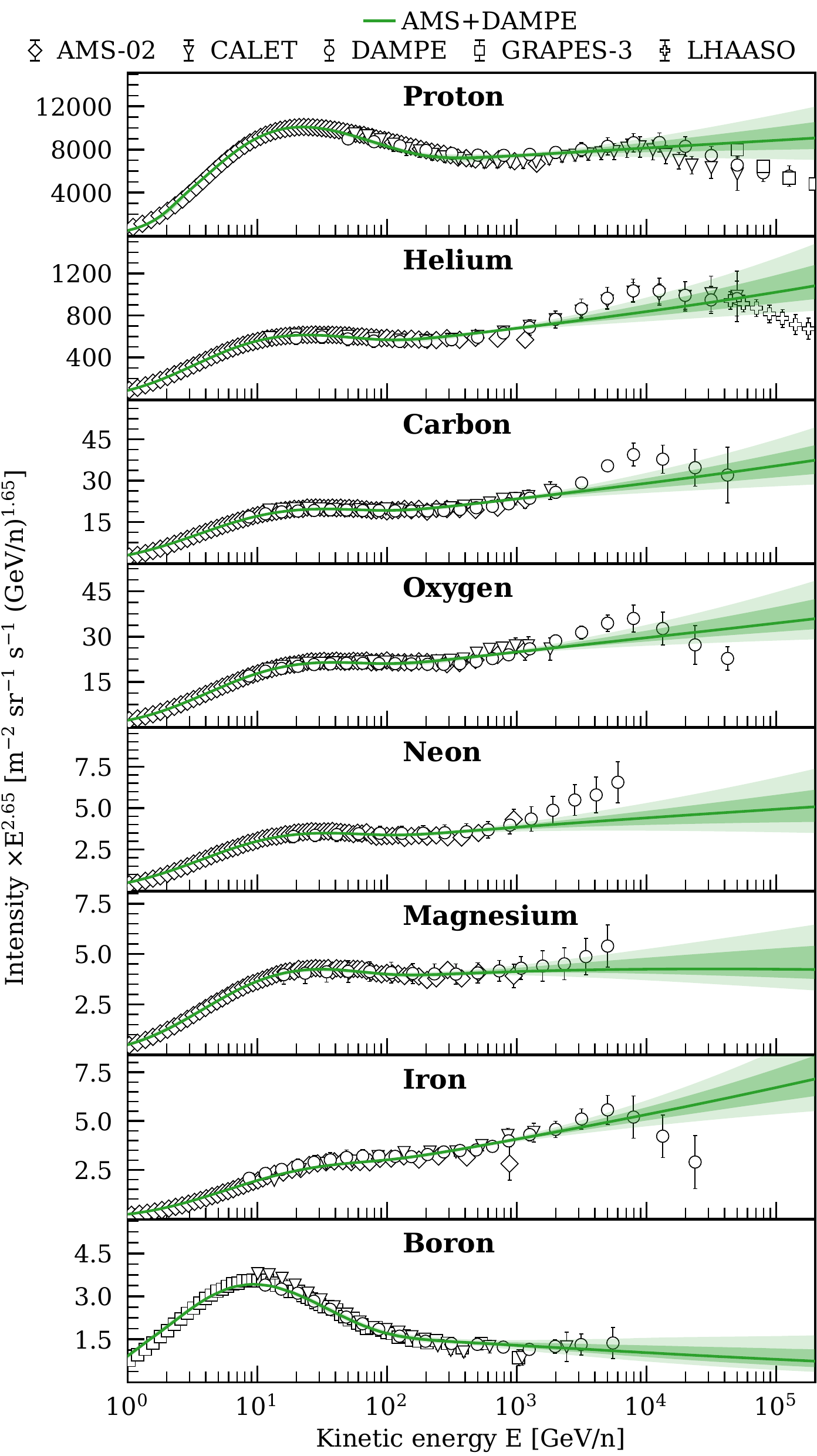}
\caption{\label{fig:spectra-BG-fit}
Fits to the combined CR spectra from AMS-02~\citep{ams_proton_2015,ams_carbon_oxygen_2017,ams_boron_2018,ams_neon_magnesium_silicon_2020,ams_iron_2021}, CALET~\citep{calet_carbon_oxygen_2020,calet2022_proton_2022,calet_boron_2022,calet_helium_2023} and DAMPE~\citep{dampe_boron_2025,dampe_neon_magnesium_silicon_2025,dampe_proton_helium_carbon_oxygen_iron_2026} experiments including GRAPES-3~\citep{grapes32024_proton_2024} for protons and LHAASO EPOS-LHC~\citep{LHAASO_He_2026} for He over the $3$--$10^5$~GeV/n range. Solid lines show the best-fit results for the AMS+CALET (blue, left) and AMS+DAMPE (green, right) cases. {The darker and lighter shaded bands represent the 68\% and 95\% credible intervals, respectively, derived from the combined posterior distributions of the propagation parameters (Figure~\ref{fig:bc_posteriors_1d_all}, Appendix~\ref{app:posterior_distribution_and_table}) and source parameters (Figure~\ref{fig:primary_1D_posteriors}, Appendix~\ref{app:posterior_distribution_and_table}).} CALET energies are scaled by $+9.97\%$ for C and B, $+9.62\%$ for O, and $+7.52\%$ for Fe.}
\end{figure*}

The spectral fits of primary CRs in the energy range of $3-10^5$~GeV/n, obtained using propagation parameters from the different B/C fit cases are shown in Figure~\ref{fig:spectra-BG-fit}. {Since the ALL case gives a B/C fit similar to the AMS+DAMPE case (see Figure~\ref{fig:BC-fit}), in the following, we discuss only the AMS+CALET and AMS+DAMPE cases for the spectral analysis. However, the results for all three cases are presented in Figure~\ref{fig:primary_1D_posteriors} and Tables~\ref{tab:source_params_species}, \ref{tab:source_params_ranges_amscalet}, and \ref{tab:source_params_ranges_compact}. The solid lines in Figure~\ref{fig:spectra-BG-fit} represent the best-fit results and the bands represent the 68\% and 95\% credible intervals which incorporate uncertainties in both the propagation and source parameters.}\footnote{To construct the credible bands, we select 1000 draws from the posterior distributions of the propagation parameters shown in Figure~\ref{fig:bc_posteriors_1d_all} (Appendix~\ref{app:posterior_distribution_and_table}). For each draw, we perform an independent MCMC fit of the primary CR spectra, keeping the corresponding propagation parameters fixed. The resulting source-parameter posterior distributions are combined with equal weight to obtain the final distributions shown in Figure~\ref{fig:primary_1D_posteriors} (Appendix~\ref{app:posterior_distribution_and_table}). We then draw $10^6$ samples from the combined source-parameter posteriors, retaining the propagation parameters associated with each sample, to construct the credible bands for the CR spectra shown in Figure~\ref{fig:spectra-BG-fit}.} The corresponding best-fit parameters $(\Gamma,f,\phi_\mathrm{P})$ for each species are listed in Table \ref{tab:source_params_species}. Both cases produce similar results up to $\sim\,10^3$~GeV/n. Above this energy, however, the AMS+DAMPE case (green lines) produces a harder spectrum, as expected from the corresponding B/C fit. Although both cases successfully reproduce the data up to $\sim\,10^3$~GeV/n, significant discrepancies with the observed spectra emerge at higher energies {for all species in the AMS+CALET case. These discrepancies are relatively less in the AMS+DAMPE case, although noticeable deviations are present for nuclei from He to Ne. To quantify the discrepancies between the model predictions and observed primary CR spectra, we use the chi-square goodness-of-fit test}\footnote{The chi-square goodness-of-fit tail probability is defined as $p=P(\chi^2_\nu\geq\chi^2_{\mathrm{obs}})$, where $\nu$ denotes the number of degrees of freedom. This probability is converted to a one-sided Gaussian-equivalent discrepancy, $Z_{\mathrm{GOF}}=\Phi^{-1}(1-p)$, where $\Phi$ is the standard normal cumulative distribution function~\citep{Cowan2011}.} {over the $10^3$--$10^4$~GeV/n range and report the corresponding Gaussian-equivalent discrepancies, $Z_{\mathrm{GOF}}$, in units of standard deviations ($\sigma$). For the AMS+CALET case, we find discrepancies in the range of $2.78\sigma-9.31\sigma$, with the largest values found for He ($7.58\sigma$) and C ($9.31\sigma$). On the other hand, the discrepancies are found to be smaller for the AMS+DAMPE case, with the largest deviations occurring for He and C at $3.49\sigma$ and $3.95\sigma$ respectively, while no statistically significant discrepancies are found for H, Mg and Fe (see Table~\ref{tab:primary_gof_comparison}).} Notably, the model presented in Figure~\ref{fig:spectra-BG-fit} is close to the most commonly adopted model in the literature (e.g.,~\citealp{Genolini2017, Bhadra2025}). We also find that none of the results is able to reproduce the observed spectral steepening of primary CRs above $\sim\,10^4$~GeV/n. Repeating the fits over different energy intervals $(3-10^4,10-10^4,10-10^5)$~GeV/n produces consistent results (see Tables \ref{tab:source_params_ranges_amscalet} and \ref{tab:source_params_ranges_compact} in Appendix ~\ref{app:posterior_distribution_and_table}).

A similar behavior is also observed for secondary boron when comparing the predicted spectrum with the observed data, especially for the AMS+CALET case  (Figure~\ref{fig:spectra-BG-fit}, bottom left panel). We find discrepancies appearing above energies where the predicted carbon and oxygen spectra begin to deviate from measurements which is at $\sim\,10^3$~GeV/n. In the boron fits, only $\phi_\mathrm{P}$ is treated as a free parameter.

\begin{figure*}[!htbp]
\centering
\includegraphics[width=0.49\textwidth]{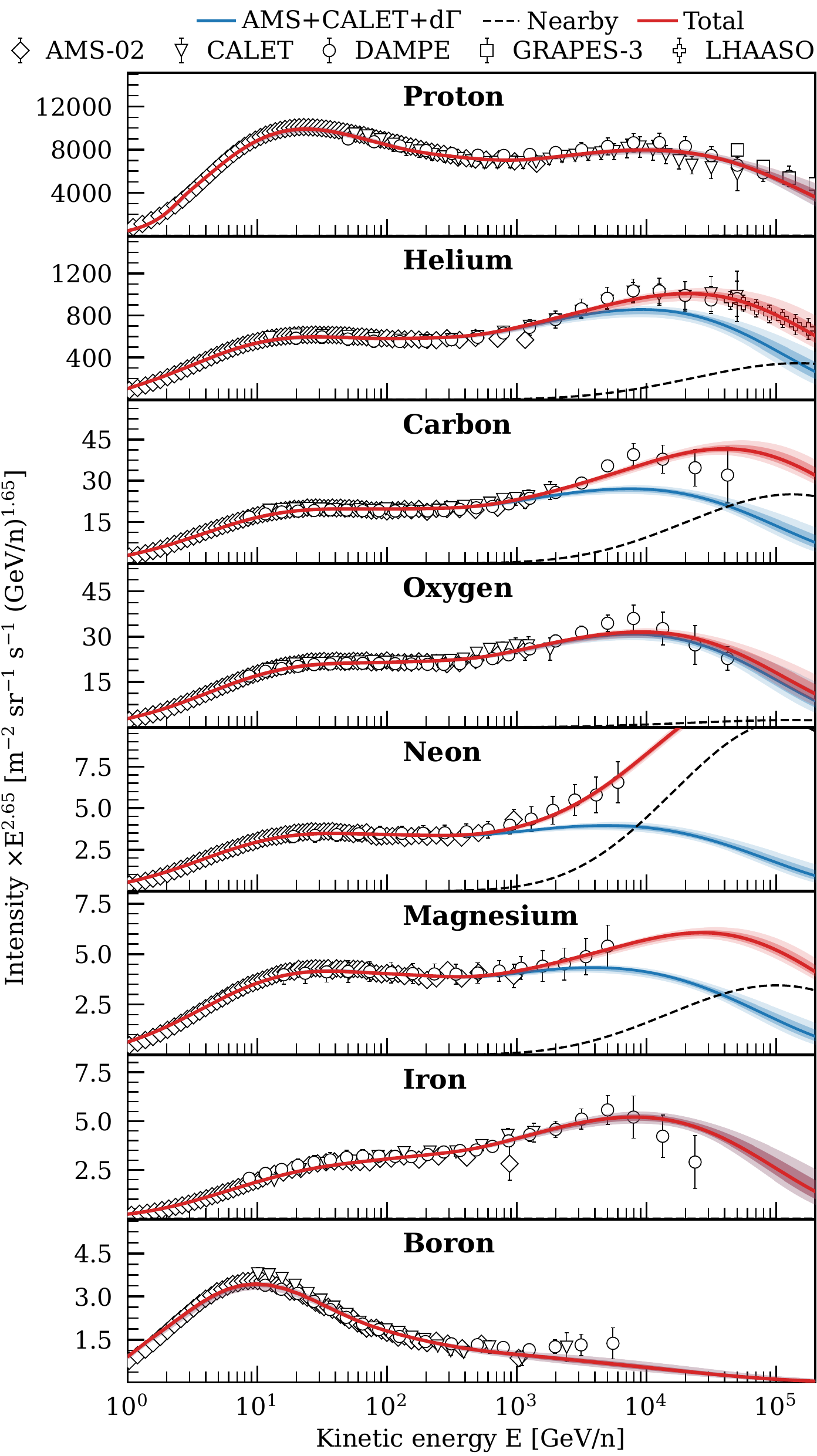}
\hfill
\includegraphics[width=0.49\textwidth]{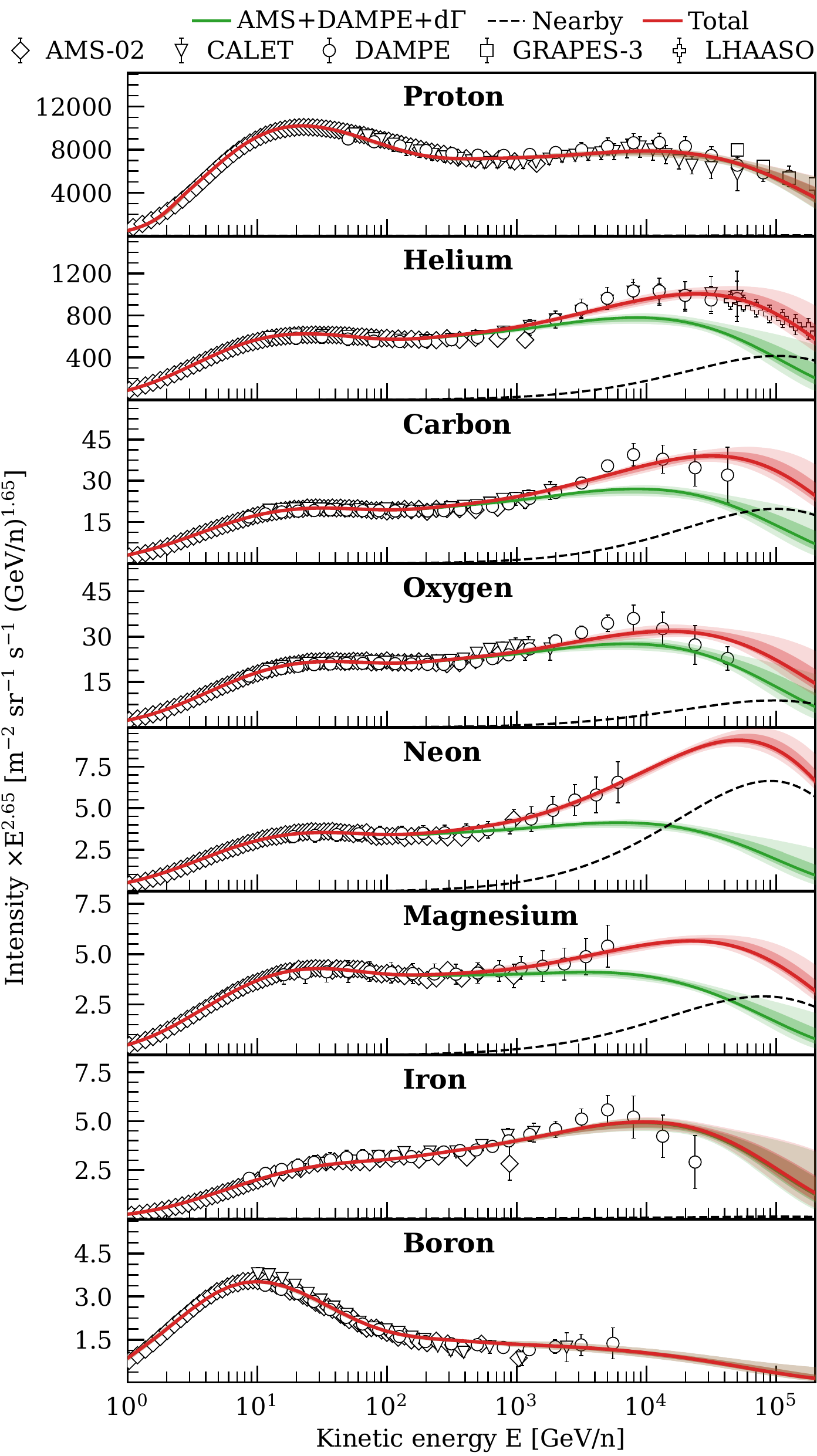}

\caption{\label{fig:spectra-hardening-nearby-fit}{Cosmic-ray spectral fits including source hardening with an exponential cut-off and a nearby-source contribution for the AMS+CALET (left panel) and AMS+DAMPE (right panel) cases. The blue/green solid lines represent the best-fit results with source hardening,  black dashed lines represent the best-fit nearby-source component, and the red solid line represents the total spectrum. The darker and lighter shaded bands represent the 68\% and 95\% credible intervals, respectively, incorporating uncertainties in both the propagation and source parameters, keeping the nearby contribution fixed. All data are the same as in Figure~\ref{fig:spectra-BG-fit}. See texts for the details of the fitting procedure.}}

\end{figure*}

\begin{table*}[!t]
\centering

\caption{Reduced chi-square ($\chi^2_{\mathrm{red}}$) and Gaussian-equivalent goodness-of-fit discrepancy ($Z_{\mathrm{GOF}}$), expressed in standard deviations ($\sigma$), for the fits to primary CR spectra for the AMS+CALET and AMS+DAMPE cases. The  goodness-of-fit is computed over $10^3$--$10^4$~GeV/n for the scenario without source hardening shown in Figure~\ref{fig:spectra-BG-fit}. With source hardening and source hardening plus nearby contribution shown in Figure~\ref{fig:spectra-hardening-nearby-fit} (blue/green and red curves respectively), the goodness-of-fit is computed over $10^3$--$2\times10^5$~GeV/n. Arrows indicate the change in the goodness-of-fit upon including the nearby-source contribution to the scenario with source hardening. Dashes indicate negligible or non-positive $Z_{\mathrm{GOF}}$, corresponding to statistically negligible tension between the model predictions and observations.}

\label{tab:primary_gof_comparison}
\begin{tabular}{llcc@{\hspace{8pt}}cc}
\hline\hline
\multirow{2}{*}{Species} & \multirow{2}{*}{Statistic}
& \multicolumn{2}{c}{Without source hardening}
& \multicolumn{2}{c}{Hardening $\rightarrow$ (Hardening + nearby source)} \\
\cmidrule(r){3-4}\cmidrule(l){5-6}
& & AMS+CALET & AMS+DAMPE & AMS+CALET & AMS+DAMPE \\
\hline
\multirow{2}{*}{H}
& $\chi^2_{\mathrm{red}}$ & 3.23 & 0.91 & $0.47 \rightarrow 0.49$ & $0.55 \rightarrow 0.58$ \\
& $Z_{\mathrm{GOF}}$ & $3.69\sigma$ & -- & -- $\rightarrow$ -- & -- $\rightarrow$ -- \\
\hline
\multirow{2}{*}{He}
& $\chi^2_{\mathrm{red}}$ & 11.37 & 3.97 & $4.95 \rightarrow 0.56$ & $7.82 \rightarrow 0.65$ \\
& $Z_{\mathrm{GOF}}$ & $7.58\sigma$ & $3.49\sigma$ & $7.90\sigma \rightarrow \text{--}$ & $11.20\sigma \rightarrow \text{--}$ \\
\hline
\multirow{2}{*}{C}
& $\chi^2_{\mathrm{red}}$ & 25.24 & 6.38 & $3.46 \rightarrow 0.61$ & $3.54 \rightarrow 0.72$ \\
& $Z_{\mathrm{GOF}}$ & $9.31\sigma$ & $3.95\sigma$ & $3.79\sigma \rightarrow \text{--}$ & $3.87\sigma \rightarrow \text{--}$ \\
\hline
\multirow{2}{*}{O}
& $\chi^2_{\mathrm{red}}$ & 10.68 & 3.21 & $0.45 \rightarrow 0.45$ & $1.71 \rightarrow 0.94$ \\
& $Z_{\mathrm{GOF}}$ & $5.58\sigma$ & $2.26\sigma$ & -- $\rightarrow$ -- & $1.52\sigma \rightarrow \text{--}$ \\
\hline
\multirow{2}{*}{Ne}
& $\chi^2_{\mathrm{red}}$ & 25.58 & 9.16 & $2.56 \rightarrow 0.10$ & $2.11 \rightarrow 0.02$ \\
& $Z_{\mathrm{GOF}}$ & $4.92\sigma$ & $2.81\sigma$ & $1.95\sigma \rightarrow \text{--}$ & $1.54\sigma \rightarrow \text{--}$ \\
\hline
\multirow{2}{*}{Mg}
& $\chi^2_{\mathrm{red}}$ & 8.97 & 2.13 & $0.34 \rightarrow 0.03$ & $0.61 \rightarrow 0.03$ \\
& $Z_{\mathrm{GOF}}$ & $2.78\sigma$ & $1.06\sigma$ & -- $\rightarrow$ -- & -- $\rightarrow$ -- \\
\hline
\multirow{2}{*}{Fe}
& $\chi^2_{\mathrm{red}}$ & 7.78 & 0.85 & $0.37 \rightarrow 0.42$ & $0.57 \rightarrow 0.65$ \\
& $Z_{\mathrm{GOF}}$ & $3.34\sigma$ & $0.19\sigma$ & -- $\rightarrow$ -- & -- $\rightarrow$ -- \\
\hline
\end{tabular}
\end{table*}

We examine whether the discrepancies in the primary spectra above $\sim\,10^3$~GeV/n can be explained by introducing a hardening in the source spectrum, as expected from the non-linear nature of DSA in SNRs \citep{Ptuskin2013}. Focusing on the AMS+CALET case first, we determine the required level of source hardening $d\Gamma=\Gamma-\Gamma_1$ relative to the best-fit proton source spectrum ($\Gamma=2.35, f=5.07\times 10^{49}\,\mathrm{erg}$; Table \ref{tab:source_params_species}) above a break rigidity $R_\mathrm{b}$ to reproduce the observed proton data, with $\Gamma_1$ denoting the source spectral index above $R_\mathrm{b}$. We adopt a smooth broken power-law at $R_\mathrm{b}$, together with an exponential cut-off of the form $\exp[-(R/R_\mathrm{cut})^a]$ at $R_\mathrm{cut}$, where $a$ characterizes the shape of the cut-off. {We perform the fit over the range of $200-2\times10^5$ GeV/n, extending up to the highest-energy data points before the observed proton spectrum begins to exhibit an upturn~\citep{grapes32024_proton_2024,lhaaso2025_proton_2025}, whose interpretation is beyond the scope of the present work. The resulting best-fit parameters   $(\Gamma_1,R_\mathrm{b},R_\mathrm{cut},a)=(2.10,0.93\times 10^3\,\mathrm{GV},7.20\times 10^4\,\mathrm{GV},0.52)$, giving $d\Gamma=0.25$, successfully reproduces the proton data as shown in Figure~\ref{fig:spectra-hardening-nearby-fit} (top-left panel, blue solid line)}. {The darker and lighter shaded bands in the figure represent the 68\% and 95\% credible intervals, respectively, which account for uncertainties in the propagation parameters (Figure~\ref{fig:bc_posteriors_1d_all}), source parameters (Figure~\ref{fig:primary_1D_posteriors}), and source-hardening parameters (Figure~\ref{fig:source_hardening_posterior}).} However, applying the same set of $(d\Gamma, R_\mathrm{b}, R_\mathrm{cut}, a)$ to other primary species does not provide a satisfactory solution across all species. {Over $10^3$--$2\times10^5$~GeV/n, the AMS+CALET case shows discrepancy levels of $7.90\sigma$ for He, $3.79\sigma$ for C, and $1.95\sigma$ for Ne, while the remaining species show no statistically significant discrepancies, although this finding is less robust for Mg due to the limited number of data points available at high energies (see Table~\ref{tab:primary_gof_comparison}).} This inconsistency demonstrates that a rigidity dependent source hardening, with common $(d\Gamma, R_\mathrm{b}, R_\mathrm{cut}, a)$ values across all species, is insufficient to explain the data, unless species-dependent hardening parameters are introduced \citep{Chen_2025_ICRC_break_in_D_not_sufficient}. Repeating the analysis for the AMS+DAMPE case leads to a similar conclusion, with different best-fit values, {$(\Gamma_1,R_\mathrm{b},R_\mathrm{cut},a)=(2.33,1.93\times 10^3\,\mathrm{GV},1.20\times 10^5\,\mathrm{GV},0.65)$, giving $d\Gamma=0.09$. For this case, the discrepancies over the $10^3$--$2\times10^5$~GeV/n range are $11.20\sigma$ for He, $3.87\sigma$ for C, $1.52\sigma$ for O, and $1.54\sigma$ for Ne.} Posterior corner plots of the fits for the two cases are presented in Figure \ref{fig:source_hardening_posterior} (Appendix~\ref{app:posterior_corner_spectral_hardening_proton}). The inferred $R_\mathrm{cut}$ values, which correspond to {$\sim\,(70-120)\times 10^3$~GeV} for protons, are consistent with the maximum energies of particles predicted by DSA theory applied to supernova shocks~\citep{Lagage1983, Ptuskin2012, Cristofari2021}, as well as with estimates from multi-wavelength observations of SNRs~\citep{HESS2018a, HESS2018b}.

These findings indicate the presence of an additional CR component that dominates above $\sim\,10^4$~GeV/n with negligible contribution at lower energies. This behavior points to a steeply rising component, similar to that expected from a nearby source {~\citep{Bhadra2025}}. To quantify this contribution, we first focus on helium in the AMS+CALET case. We fix the model spectrum including source hardening (Figure~\ref{fig:spectra-hardening-nearby-fit} left panel, solid blue line, hereafter ``background"), and introduce an additional nearby component on top of it. A combined fit to the helium data is then performed, together with LHAASO measurements~\citep{LHAASO_He_2026}, above $10^3$~GeV/n to determine the source distance $r_\mathrm{s}$, the elapsed time since particles are released $t_{\mathrm{s}}$ (assuming burst-like injection), and the helium injection fraction $f_\mathrm{He}$ of the nearby component. We consider the nearby source to have the same spectral parameters $(\Gamma, d\Gamma, R_\mathrm{b},a)$ as the background, but with an exponential cut-off $R_\mathrm{cut}$ at higher rigidity, thereby representing a source or class of sources capable of accelerating CRs beyond the energies typically reached by regular SNRs in the Galaxy. CR propagation from the nearby source is treated in a time-dependent diffusion model ~\citep{Thoudam2012b}, analogous to Equation~\ref{eq-diffu}, with propagation parameters fixed to those of the background. The best-fit source parameters are found to be {$(r_\mathrm{s}, t_{\mathrm{s}}, f_\mathrm{He}, R_\mathrm{cut})=(398\alpha\,\mathrm{pc}, 7.22\times10^3\alpha^2\,\mathrm{yr}, 4.86\times10^{49}\alpha^3\,\mathrm{erg}, 6.87\times10^5\,\mathrm{GV})$}, where the scaling factor, $\alpha>0$, accounts for the degenerate set of $(r_\mathrm{s}, t_{\mathrm{s}}, f_\mathrm{He})$ values that produce the same nearby flux at Earth. {The inferred $R_\mathrm{cut}$ value is about a factor of $10$ larger than that of the background component.} {Figure~\ref{fig:spectra-hardening-nearby-fit} left panel} shows the corresponding best-fit nearby contribution (black dashed) and total spectrum (red) for $\alpha=1$. For other species, we fix $(r_\mathrm{s}, t_{\mathrm{s}}, R_\mathrm{cut})$ to the best-fit values from helium and vary only their injection fractions. The resulting spectra are also shown in {Figure~\ref{fig:spectra-hardening-nearby-fit} left panel}, corresponding to best-fit injection fractions of {0.113 (H), 1.40 (C), 0.173 (O), 1.46 (Ne), 0.734 (Mg), and $4.0\times10^{-5}$ (Fe)} in units of $10^{49}$~erg. A similar analysis for the AMS+DAMPE case yields {the best-fit nearby source parameters $(r_\mathrm{s}, t_{\mathrm{s}}, f_\mathrm{He}, R_\mathrm{cut})=(226\,\mathrm{pc}, 3.27\times10^3\,\mathrm{yr}, 5.40\times10^{49}\,\mathrm{erg}, 3.72\times10^5\,\mathrm{GV})$ for $\alpha=1$. The corresponding injection fractions for the other species are found to be $0.197$ (H), $0.827$ (C), $0.596$ (O), $0.659$ (Ne), $0.530$ (Mg), and $0.0225$ (Fe) in units of $10^{49}$~erg}. Introducing only the nearby component without source hardening in the background spectrum does not provide a satisfactory fit, especially in the {AMS+DAMPE} case.

For the AMS+CALET case, for example, imposing an upper limit of $f_\mathrm{He}<10^{50}$~erg {$(\alpha<1.27)$} constrains the nearby source parameters to {$(r_\mathrm{s}, t_{\mathrm{s}})\lesssim\,(507\,\mathrm{pc}, 1.17\times10^4\,\mathrm{yr})$}. Candidate sources satisfying this $r_\mathrm{s}$ limit include individual supernova remnants such as Vela~\citep{Sushch2011} and Monogem~\citep{Cappiello2023}, supernovae in the starburst Gould Belt region~\citep{Grenier2000}, star clusters~\citep{Padilha2026} {and supernovae in the local OB associations \citep{Quintana2026}. The latter are of particular interest for the nearby source candidate proposed in this work, as massive OB stars ($\sim 25-40~M_{\odot}$) are characterized by hydrogen-stripped envelopes that are rich in He and C, providing a possible natural explanation for the inferred CR composition of the nearby source. Moreover, the magnetic fields in the winds of these stars can be substantially stronger than those in the interstellar medium, potentially enabling supernova shocks propagating through these winds to accelerate particles to energies well beyond those attainable by regular supernova remnants in the Galaxy \citep{Biermann1993,Stanev1993}. This scenario is consistent with the higher rigidity cut-off $R_\mathrm{cut}$ inferred for the nearby source compared to that of the background CR component.}

\begin{figure}[t]
\centering
\includegraphics[width=\columnwidth]{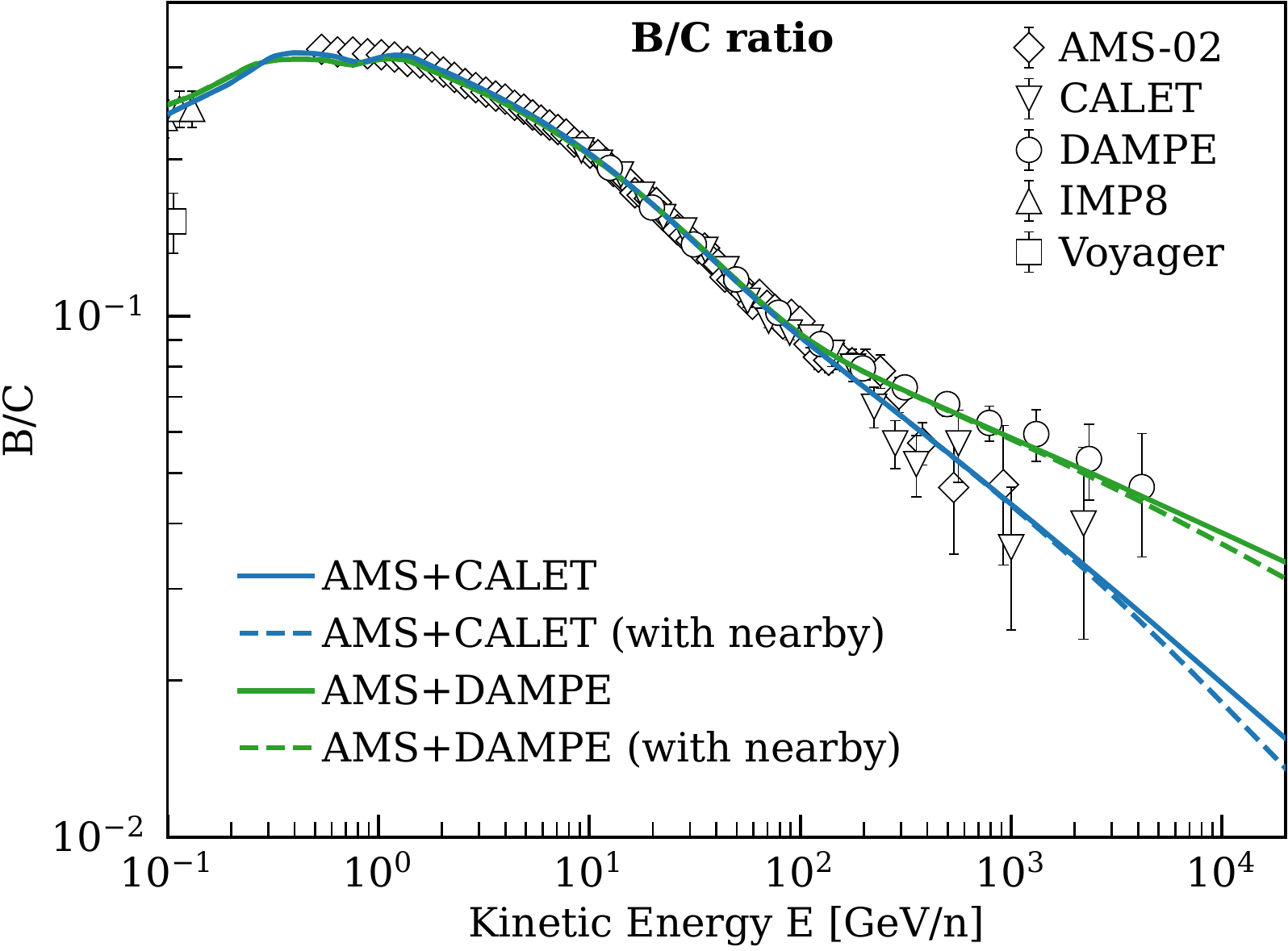}
\caption{\label{fig:BC-with-nearby}{Effect of the nearby-source contribution on the predicted B/C ratio for the AMS+CALET (blue) and AMS+DAMPE (green) cases. Solid lines show the corresponding best-fit results from Figure~\ref{fig:BC-fit}, while dashed lines represent the predicted B/C ratios after including the nearby-source contribution. Data are the same as in Figure~\ref{fig:BC-fit}.}}
\end{figure}

For boron, the total spectrum after inclusion of the nearby source is expected to remain identical to that of the background component (Figure~\ref{fig:spectra-hardening-nearby-fit}, bottom row), since secondary boron production in the interstellar medium from primaries originating in the nearby source is negligible~\citep{Thoudam2008}. Notably, the boron background in the AMS+CALET case is steeper above $\sim\,200$~GeV/n than in the AMS+DAMPE case, despite having similar carbon and oxygen spectra. This difference arises from the steeper diffusion index $\delta_2$ and lower rigidity break $R_2$ in the AMS+CALET case (Table \ref{tab:BC_params}). {The contribution of the nearby source to the primary CR fluxes is expected to suppress the B/C ratio at energies where this contribution becomes significant. In our model, this suppression becomes apparent above $\sim~4\times 10^3$~GeV/n, as shown in Figure~\ref{fig:BC-with-nearby}. Future measurements of the B/C ratio at these energies can provide an important test of our model predictions. However, the interpretation of such measurements at these energies may be complicated by additional processes, such as the reacceleration of CRs by strong supernova shocks in the Galaxy~\citep{Blasi2017} and the production of secondary CRs within the source environment~\citep{Cowsik2010}.}

As an alternative to the nearby source interpretation, we examine whether the discrepancy can be explained by an additional background component with the same source index and propagation parameters as the background component in Figure~\ref{fig:spectra-hardening-nearby-fit}, but with a higher exponential rigidity cut-off. We find that this scenario fails to adequately describe the data above $\sim\,10^4$~GeV/n in both cases. To account for the excess, the additional background must dominate above $\sim\,10^4$~GeV/n, while remaining insignificant around $10^3$~GeV/n and below. We test this latter scenario for helium by replacing the nearby component with an additional background having a source spectrum of the form $\propto E^{-\gamma}\exp(-E/E_\mathrm{cut})$. The resulting fits provide a source index of {$\gamma\sim\,1.0-1.5$} for both the AMS+CALET and AMS+DAMPE cases, which is significantly harder than the predictions of DSA theory for astrophysical shocks (see e.g.,~\citealp{Drury1983}).

\section{Conclusions}
\label{sec:conc}

We have demonstrated that CR propagation parameters determined from the latest B/C measurements fail to reproduce the observed spectra above $\sim\,10^3$~GeV/n. This discrepancy cannot be resolved satisfactorily by introducing a hardening in the source spectrum. The addition of a nearby CR component, along with source hardening, provides a consistent explanation across all CR species, while simultaneously explaining all the spectral features up to $\sim\,2\times 10^5$~GeV/n. Our results demonstrate that none of the proposed mechanisms for the spectral hardening above $\sim\,300$~GeV/n can individually explain all the spectral features. 
\\
\\
\textit{Acknowledgements:} Funding from the Khalifa University RIG-S-2023-070 grant is acknowledged. {The computational resources and support provided by Khalifa University's high-performance computing and research computing facilities are also acknowledged.}

\onecolumngrid
\clearpage
\appendix

\section{Posterior distributions and best-fit spectral parameters for different fit ranges}
\label{app:posterior_distribution_and_table}
\begin{figure*}[htbp]
    \centering
    
    \includegraphics[width=\textwidth]{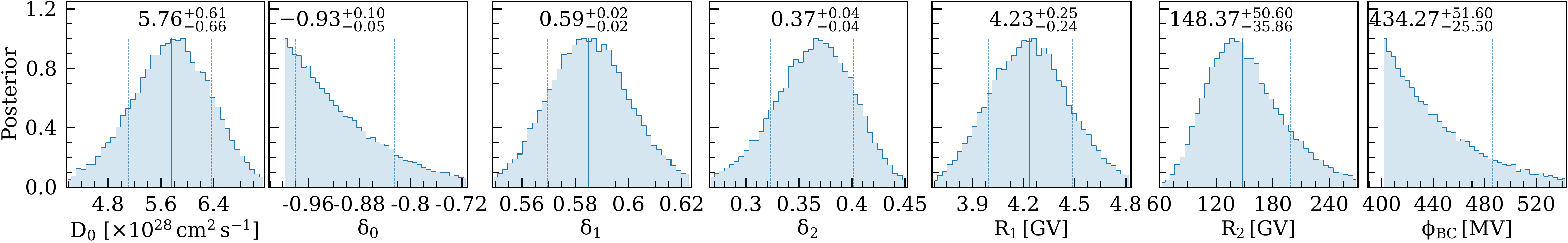}\\[2pt]
    \includegraphics[width=\textwidth]{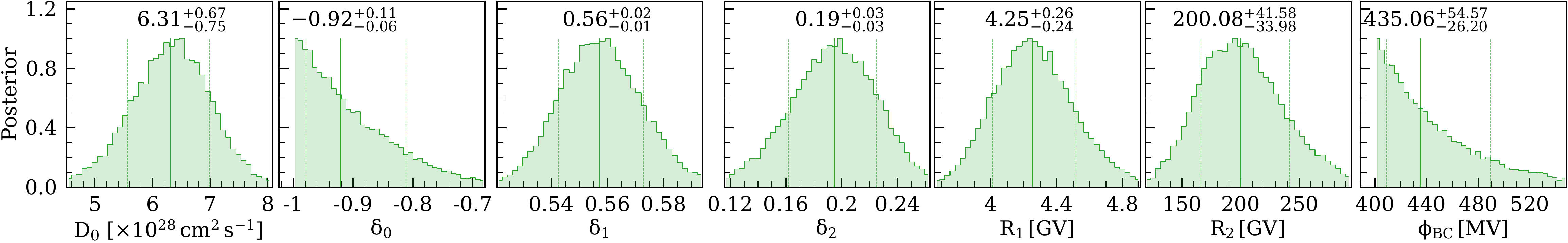}\\[2pt]
    \includegraphics[width=\textwidth]{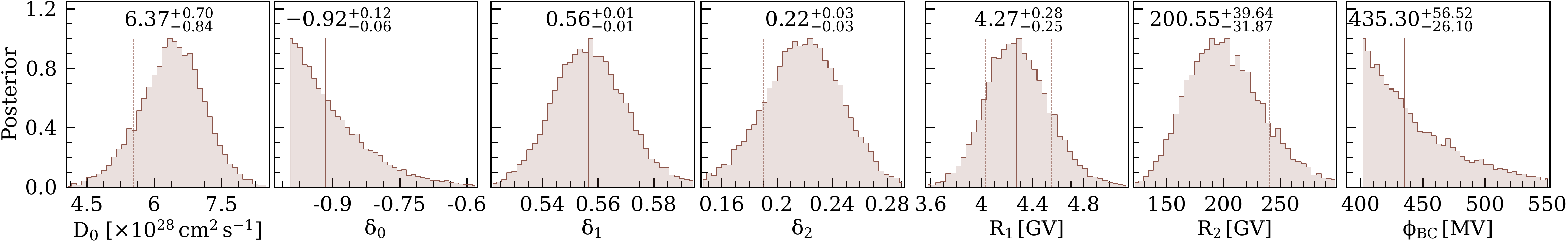}
    \caption{1D posterior distributions of the B/C fit parameters for the three combinations of the high-energy datasets: AMS+CALET (blue), AMS+DAMPE (green) and ALL (brown). The fit range is $0.1 -10^4$ GeV/n. The vertical thick-solid lines represent the median values and the vertical thin-dotted lines denote the central 68\% credible intervals}.
    \label{fig:bc_posteriors_1d_all}
\end{figure*}

\begin{figure*}[p]
    \centering
    \includegraphics[width=\textwidth,height=0.95\textheight,keepaspectratio]{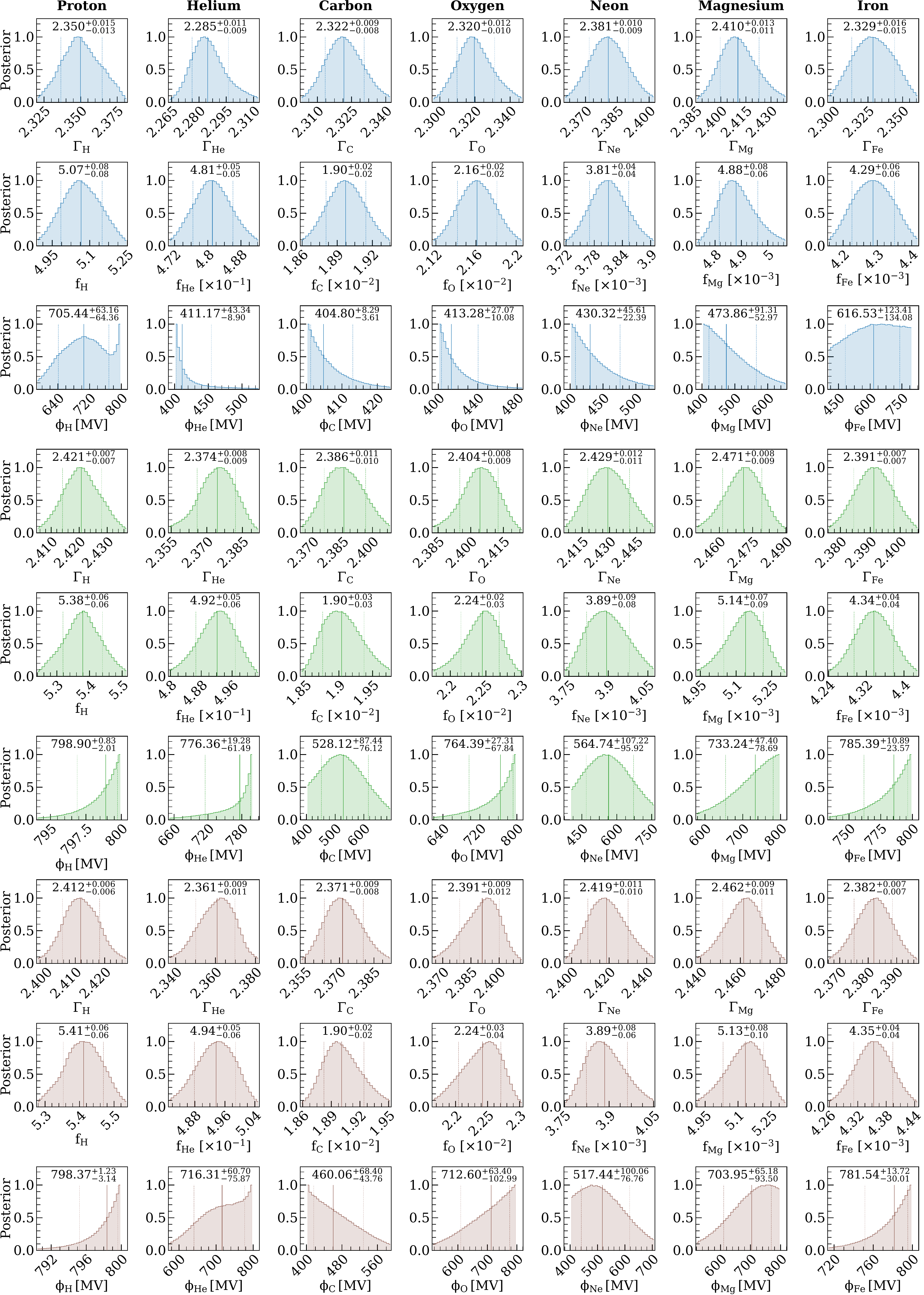}
    
    \caption{1D posterior distributions of CR spectral fit parameters for the AMS+CALET (blue), AMS+DAMPE (green), and ALL (brown) cases, over the $3$--$10^5\,\mathrm{GeV/n}$ fit range. {The distributions include uncertainties in both the propagation parameters constrained by the B/C fits and the source parameters determined from the spectral fits.} The $f$ values are expressed in units of $10^{49}$ erg, with additional scaling factors indicated on the respective axes. Vertical thick-solid lines indicate the posterior medians, while vertical thin-dotted lines mark the central 68\% credible intervals.}

    \label{fig:primary_1D_posteriors}
\end{figure*}

Figure \ref{fig:bc_posteriors_1d_all} presents marginalized posterior distributions obtained from the B/C fits for the three high-energy data set combinations: AMS+CALET (blue), AMS+DAMPE (green) and ALL (brown). 
Figure~\ref{fig:primary_1D_posteriors} shows the corresponding {combined posterior distributions from the spectral fits, incorporating uncertainties in the propagation parameters constrained by the B/C fits,} over $3-10^5$~GeV/n for the different primary CR species considered in this work. For each distribution, the median and 68\% credible interval are indicated. The best-fit parameters from spectral fits performed over  different energy ranges ($3-10^4, 10-10^4, 10-10^5$~GeV/n) are listed in Table \ref{tab:source_params_ranges_amscalet} for the AMS+CALET case and in Table \ref{tab:source_params_ranges_compact} for the AMS+DAMPE and ALL cases.

\begin{table*}[htbp]
\caption{Best-fit parameters of CR spectral fits for the AMS+CALET case for fit ranges $(3-10^4/10-10^4/10-10^5)$~GeV/n (listed in that order).}
\label{tab:source_params_ranges_amscalet}
\centering
\renewcommand{\arraystretch}{0.9}
\begin{tabular}{cccc}
\hline\hline
Species & $\Gamma$ & $f\,[\times 10^{49}\,\mathrm{erg}]$ & $\phi_{\mathrm{P}}\,[\mathrm{GV}]$ \\
\hline
H  & 2.36/2.35/2.34 & 5.13/4.97/4.88 & 0.76/0.59/0.49 \\
He & 2.29/2.29/2.28 & 0.478/0.477/0.477 & 0.45/0.40/0.40 \\
C  & 2.32/2.31/2.31 & $(1.89/1.86/1.86)\times10^{-2}$ & 0.40/0.40/0.40 \\
O  & 2.33/2.33/2.32 & $(2.14/2.14/2.14)\times10^{-2}$ & 0.40/0.40/0.40 \\
Ne & 2.38/2.37/2.37 & $(3.78/3.76/3.76)\times10^{-3}$ & 0.40/0.40/0.40 \\
Mg & 2.40/2.41/2.41 & $(4.81/4.83/4.83)\times10^{-3}$ & 0.41/0.40/0.40 \\
Fe & 2.33/2.32/2.33 & $(4.27/4.23/4.23)\times10^{-3}$ & 0.60/0.40/0.40 \\
B  & --- & --- & 0.40/0.40/0.40 \\
\hline
\end{tabular}
\end{table*}

\begin{table*}[htbp]
\caption{Best-fit parameters of CR spectral fits for the AMS+DAMPE and ALL cases for fit ranges $(3-10^4/10-10^4/10-10^5)$~GeV/n (listed in that order).}
\label{tab:source_params_ranges_compact}
\centering
\renewcommand{\arraystretch}{0.9}
\begin{tabular}{ccccccc}
\hline\hline
Species
& \multicolumn{2}{c}{$\Gamma$}
& \multicolumn{2}{c}{$f\,[\times 10^{49}\,\mathrm{erg}]$}
& \multicolumn{2}{c}{$\phi_{\mathrm{P}}\,[\mathrm{GV}]$} \\
\cmidrule(r{0.8em}){2-3}
\cmidrule(l{0.8em}r{0.8em}){4-5}
\cmidrule(l{0.8em}){6-7}
& AMS+DAMPE & ALL
& AMS+DAMPE & ALL
& AMS+DAMPE & ALL \\
\hline
H  & 2.41/2.42/2.43 & 2.41/2.41/2.42 & 5.37/5.44/5.47 & 5.40/5.46/5.47 & 0.80/0.80/0.80 & 0.80/0.80/0.80 \\
He & 2.38/2.38/2.37 & 2.37/2.36/2.35 & 0.494/0.491/0.485 & 0.496/0.485/0.481 & 0.80/0.71/0.58 & 0.76/0.48/0.40 \\
C  & 2.39/2.38/2.38 & 2.37/2.37/2.37 & $(1.90/1.88/1.88)\times10^{-2}$ & $(1.90/1.89/1.89)\times10^{-2}$ & 0.53/0.40/0.40 & 0.47/0.40/0.40 \\
O  & 2.40/2.40/2.41 & 2.39/2.38/2.39 & $(2.25/2.20/2.27)\times10^{-2}$ & $(2.24/2.18/2.21)\times10^{-2}$ & 0.79/0.53/0.78 & 0.72/0.40/0.52 \\
Ne & 2.43/2.42/2.42 & 2.42/2.42/2.42 & $(3.87/3.83/3.83)\times10^{-3}$ & $(3.86/3.85/3.85)\times10^{-3}$ & 0.54/0.40/0.40 & 0.49/0.40/0.40 \\
Mg & 2.48/2.47/2.47 & 2.47/2.45/2.45 & $(5.21/5.11/5.11)\times10^{-3}$ & $(5.17/5.01/5.01)\times10^{-3}$ & 0.79/0.62/0.62 & 0.74/0.44/0.44 \\
Fe & 2.39/2.40/2.40 & 2.38/2.39/2.39 & $(4.34/4.43/4.46)\times10^{-3}$ & $(4.36/4.42/4.45)\times10^{-3}$ & 0.80/0.80/0.80 & 0.80/0.74/0.80 \\
B  & --- & --- & --- & --- & 0.55/0.47/0.54 & 0.48/0.40/0.40 \\
\hline
\end{tabular}%
\end{table*}


\section{Posterior triangle plots for proton spectrum fit with source hardening}
\label{app:posterior_corner_spectral_hardening_proton}

\begin{figure}[htbp]
    \centering
    \includegraphics[width=0.49\textwidth,height=0.42\textheight,keepaspectratio]{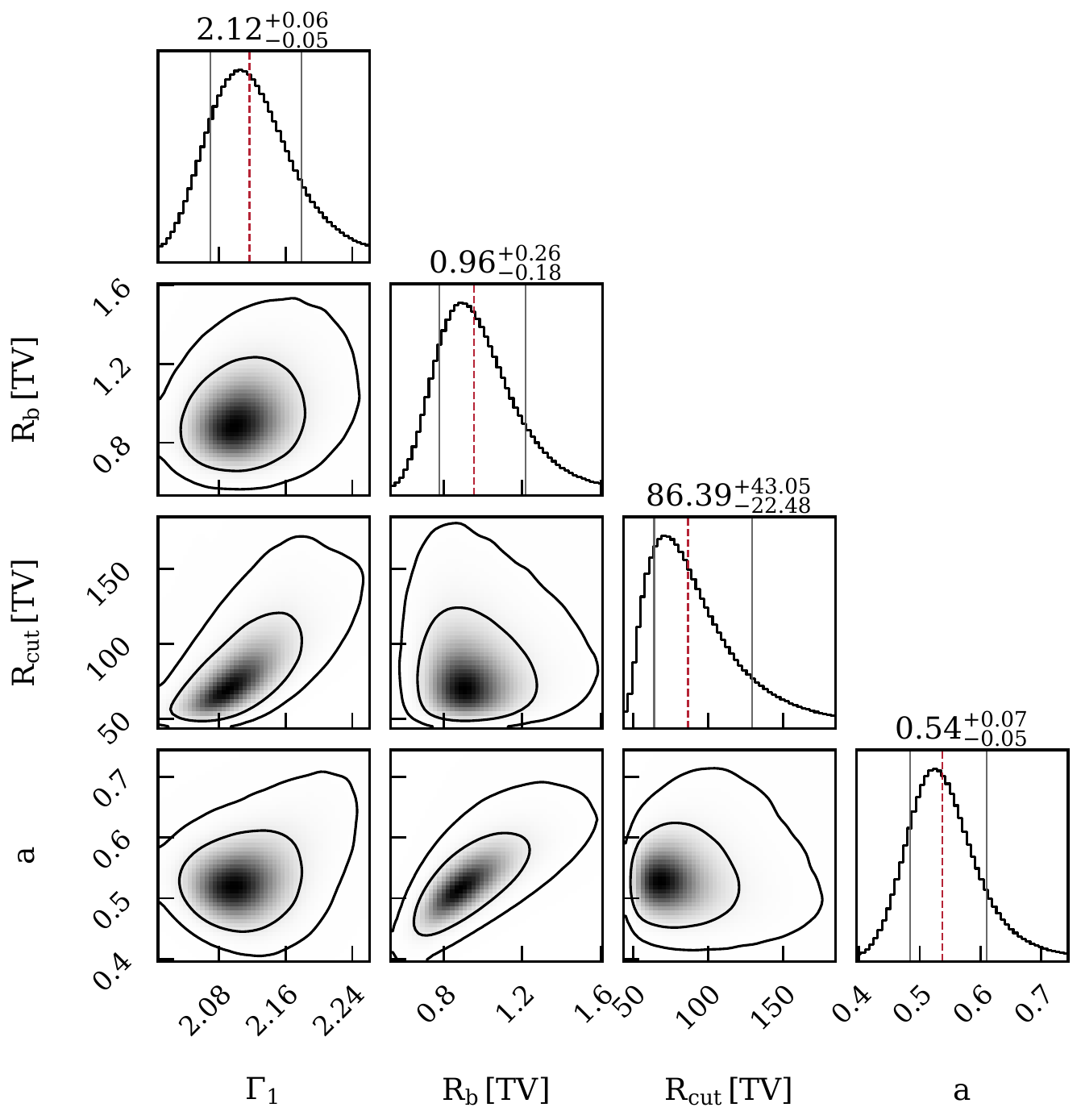}
    \hfill
    \includegraphics[width=0.49\textwidth,height=0.42\textheight,keepaspectratio]{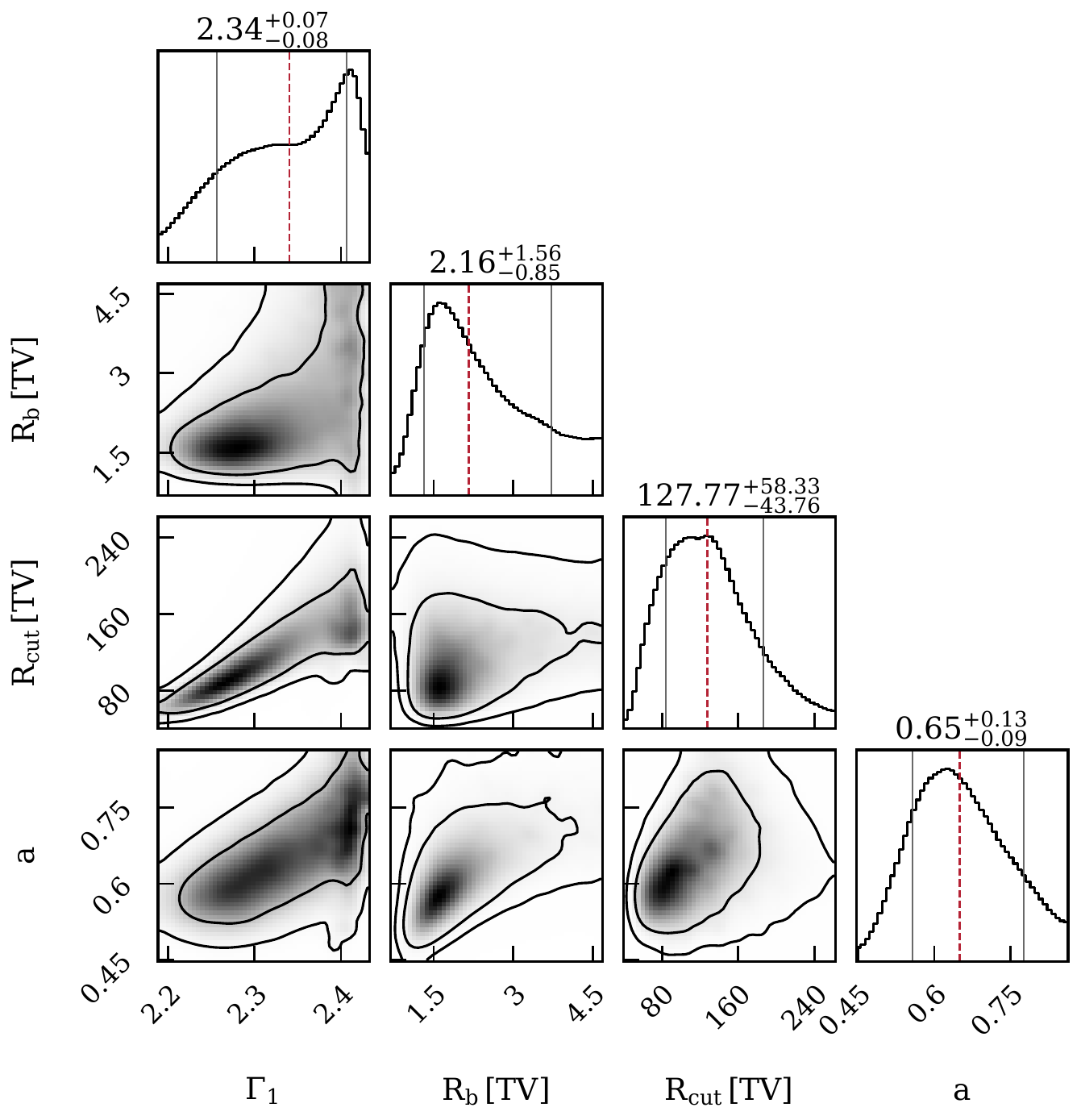}

\caption{{Combined posterior triangle plots} for the spectral fits of protons with source hardening for the AMS+CALET (left) and AMS+DAMPE cases (right), {incorporating uncertainties in the propagation and source parameters.} The diagonal panels show the one-dimensional marginalized posterior distributions of {$(\Gamma_1,R_\mathrm{b},R_\mathrm{cut},a)$}. The vertical red-dashed lines represent median values and vertical gray lines denote the 68\% credible intervals. The off-diagonal panels show the corresponding two-dimensional marginalized posterior distributions, with inner and outer contours enclosing the 68\% and 95\% credible regions, respectively. The fit range is {$200$--$2\times10^5$~GeV/n}.}
\label{fig:source_hardening_posterior}
\end{figure}

Figure~\ref{fig:source_hardening_posterior} shows the {combined posterior triangle plots} from fits to the proton spectrum using the background component after including hardening in the source spectrum, for the AMS+CALET (left) and AMS+DAMPE (right) cases{, incorporating uncertainties in both the propagation and source parameters}.

\clearpage
\bibliographystyle{aasjournalv7}
\bibliography{ref}

\end{document}